\documentclass[conference]{IEEEtran}
\IEEEoverridecommandlockouts
\usepackage[a4paper, total={184mm,239mm}]{geometry}

\usepackage{cite}
\usepackage{amsmath,amssymb}
\usepackage{graphicx}
\usepackage{booktabs}
\usepackage{tabularx}
\usepackage{multirow}
\usepackage{colortbl}
\usepackage{xcolor}
\usepackage{microtype}
\usepackage{balance}
\usepackage{flafter}
\usepackage[normalem]{ulem}

\usepackage{tikz}
\usetikzlibrary{arrows.meta,positioning,fit,backgrounds,calc,shapes.geometric}

\newif\ifdraftnotes
\draftnotestrue

\definecolor{cInput}  {HTML}{ECEFF1}
\definecolor{cAgent}  {HTML}{FFF3CD}
\definecolor{cWrite}  {HTML}{D8E7F5}
\definecolor{cAccept} {HTML}{D9EFD9}
\definecolor{cBad}    {HTML}{F8D7DA}
\definecolor{cEdge}   {HTML}{5A6672}
\definecolor{cGood}   {HTML}{2E7D32}
\definecolor{cWarn}   {HTML}{C62828}

\newcommand{\aeg}{AEG}
\newcommand{\autoperf}{\textsc{AutoPerf}}
\newcommand{\autocpu}{\textsc{AutoCPU}}

\begin{document}

\title{\autoperf: Automated Construction of Attributable\\
Cycle-Level CPU Performance Models from RTL}

\author{\IEEEauthorblockN{Ya Wang\textsuperscript{1},
Zeyu Han\textsuperscript{2},
Jiang Xu\textsuperscript{3},
Wei Zhang\textsuperscript{1}}
\IEEEauthorblockA{\textsuperscript{1}Hong Kong University of Science and Technology (HKUST), Hong Kong\\
\textsuperscript{2}Nanjing University, China\\
\textsuperscript{3}The Hong Kong University of Science and Technology (Guangzhou), China\\
ywangmu@connect.ust.hk, 231880484@smail.nju.edu.cn, jiang.xu@hkust-gz.edu.cn, wei.zhang@ust.hk}}

\maketitle

\begin{abstract}
Cycle-level performance models must remain aligned with RTL to guide iterative processor design.
Recent LLM-based approaches automate this alignment through simulator edits selected by aggregate cycle error, where no step anchors an edit to RTL before execution, and a low error afterwards does not identify the mechanisms behind residual discrepancies.
We present \autoperf{}, in which the agent writes instead into an RTL-linked Arch Event Graph (AEG), a closed executable representation shared by construction, checking, and calibration.
The AEG makes instruction progress, resource constraints, and timing ownership explicit, with typed contracts for stateful providers.
An agent constructs the model from RTL evidence, deterministic checks govern admission, and a gem5 runtime executes it.
Trace-guided calibration directs revisions to AEG constructs and providers.
On the in-order CVA6 and out-of-order RSD cores, \autoperf{} reaches 5.64\% and 3.87\% cycle MAPE on 19 held-out Embench-IoT programs (0.99\% and 3.89\% on 28 calibration kernels), 1.7$\times$ to 8.2$\times$ lower than baseline under equal round budgets.
Counter comparisons assess mechanism-event agreement, and trace-based case studies localise the timing mismatches that remain.
\end{abstract}


\section{Introduction}
\label{sec:introduction}

\begin{figure}[t]
\centering
\includegraphics[width=\columnwidth]{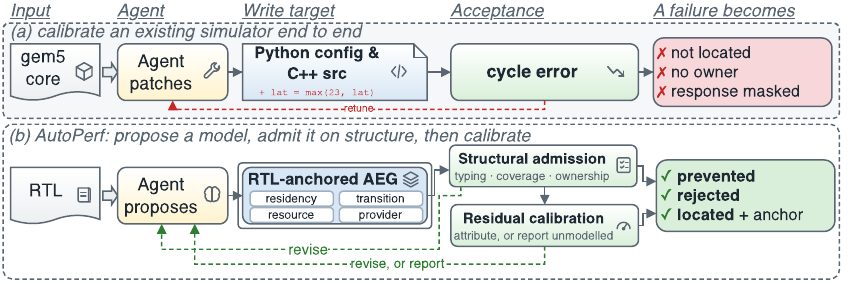}
\caption{Agent-driven modelling workflows for the same RTL design: free-form simulator
edits accepted by cycle error, versus \autoperf{}'s RTL-linked AEG with
structural admission followed by calibration.}
\label{fig:teaser}
\end{figure}

Cycle-level performance models provide critical support for
microarchitectural exploration and iterative processor design.  A model
guides design decisions, which are implemented in RTL, and serves as the
starting point for the next round of exploration.  To remain a reliable
basis for subsequent decisions, the model must stay aligned with the
implemented RTL.  Maintaining this alignment is typically manual work, in
which architects compare model and RTL, identify discrepancies in
performance-relevant behaviour, and revise the model or the design.

Prior work addresses different aspects of this task.  Mechanistic
models~\cite{eyerman_mechanistic_2009} and abstracted
simulators~\cite{carlson_sniper_2011} fix the model structure in advance, so
only parameter values change per target; configurable simulators such as
gem5~\cite{binkert_gem5_2011,lowepower_gem5_2020} let the structure change
as well, but only by selecting and connecting components the simulator
already implements.  Calibration studies against hardware and
RTL~\cite{butko_accuracy_2012,gutierrez_sources_2014,chatzopoulos_towards_2021,pathak_towards_2025,bao_navisim_2022,zhen_benchmarking_2026}
attribute much of the remaining error to differences in how mechanisms are
modelled~\cite{butko_accuracy_2012,gutierrez_sources_2014}, which parameter
tuning does not necessarily resolve.  Architecture description
languages make model structure explicit and generate simulators from
it~\cite{pees_lisa_1999,halambi_expression_1999,reshadi_generic_2005,qin_flexible_2003,vachharajani_liberty_2002}.
These descriptions are authored by hand from design intent: nothing
anchors a description to the implemented RTL, requires it to cover the
conditions under which the RTL stalls, or fixes which side of a
core--component boundary accounts for a delay. Ours is instead
derived from RTL: each construct carries an RTL anchor, the constructs
together must cover the sliced stall terms, and every delay has a single
owner, so the description can be checked before it runs.  RTL2$\mu$SPEC and RTL2M$\mu$PATH synthesise formally verified
per-instruction execution paths from SystemVerilog~\cite{hsiao_rtl2uspec_2021,hsiao_rtl2mupath_2024}, but attach no
delays and yield no executable timing model.  LLM agents have also been
applied to design-space exploration with
gem5~\cite{fu_gem5_2025} and RTL-to-model alignment.
CHIA~\cite{cui_chia_2026} automates the latter by using cycle counts, traces, and counters to guide edits to gem5 configuration and source code, ranking candidate models by aggregate cycle error.

CHIA shows that an agent can achieve low cycle error by editing a simulator. However, these edits are free-form, and no step of the loop anchors them to RTL. The model may therefore include terms that correspond to no RTL interval, while compensating terms can mask missing RTL constraints. Section~\ref{sec:motivation} identifies both issues in the BOOM model released with CHIA. For architects using such models to guide design decisions, accuracy alone is not enough. They also need to inspect the constraints underlying each prediction and understand where the model still departs from RTL.

Our central insight is that an agent-written model becomes checkable when the agent writes into an explicit model structure, closed and linked to RTL, instead of into simulator source (Fig.~\ref{fig:teaser}). \autoperf{} expresses this structure as the Arch Event Graph (AEG) and uses it both to constrain construction and to guide calibration. Because the constraints that govern
execution are explicit and linked to RTL evidence, they support structural checks before the model runs and the diagnosis of residual timing discrepancies afterwards. We call a model \emph{attributable} if every modelled delay has one declared owner linked to an RTL anchor, and every
residual discrepancy is either localised to a construct or provider or recorded as unmodelled.
Our contributions realise and evaluate this approach:

\begin{itemize}\itemsep2pt
\item We introduce the Arch Event Graph (AEG), an executable IR
with explicit instruction transitions, resource constraints,
and single-owner timing. Stateful components become
providers with typed boundary contracts.

\item We develop an agent workflow that constructs an \aeg{}
from RTL evidence, with deterministic admission checks and
a gem5 runtime for \aeg{} execution. Trace-guided calibration
directs revisions to constructs and contracts.

\item We evaluate \autoperf{} on CVA6 and RSD against two
baselines, with counter-level comparison, timing-error
attribution and workload bottleneck localisation.
\end{itemize}

\section{What Free-Form Edits Leave Unchecked}
\label{sec:motivation}

CHIA's agent edits gem5 parameters and C++ source, and every candidate that builds and runs is kept and ranked by mean cycle error over a program set. We audit the released BOOM-aligned model to ask what this workflow leaves unchecked: whether each added term corresponds to RTL, and whether each RTL constraint appears in the model.
Table~\ref{tab:audit} illustrates three types of mechanism
mismatch using examples from the BOOM-aligned model released
with CHIA~\cite{cui_chia_2026}.  Our reconstruction yields a $3.05\%$ mean
cycle error; we examine it through diagnostic interventions without
rerunning the agent search.

\begin{table}[!t]
\centering
\caption{Audit of the BOOM-aligned model released with
CHIA~\cite{cui_chia_2026}.}
\label{tab:audit}
\footnotesize
\setlength{\tabcolsep}{3.5pt}
\renewcommand{\arraystretch}{1.0}
\begin{tabularx}{\linewidth}{
  @{\hspace{4pt}}>{\raggedright\arraybackslash}p{0.27\linewidth}
  >{\raggedright\arraybackslash}X@{\hspace{4pt}}
}
\toprule
\textbf{Mechanism} & \textbf{Mismatch and evidence} \\
\midrule
Issue width
\newline\tikz[baseline=(t.base)]{\node[fill=cBad, rounded corners=2pt, inner xsep=2.4pt, inner ysep=0.8pt,
          text=cWarn, font=\sffamily\scriptsize] (t) {\hspace{7pt}unrepresented};
    \fill[cWarn] ($(t.west)+(2.6pt,0)$) -- ++(1.8pt,-2.0pt) -- ++(4.2pt,0)
      -- ++(0,4.0pt) -- ++(-4.2pt,0) -- cycle;
    \fill[cBad] ($(t.west)+(5.6pt,0)$) circle (0.65pt);
  }
&
RTL caps each INT queue at 2 issues per cycle; the model allows 4.
Capping the model at 2 aligns all six integer-burst throughput
slopes with RTL.
\\
\addlinespace[2pt]
Load-miss latency
\newline\tikz[baseline=(t.base)]{\node[fill=cBad, rounded corners=2pt, inner xsep=2.4pt, inner ysep=0.8pt,
          text=cWarn, font=\sffamily\scriptsize] (t) {\hspace{7pt}masked sensitivity};
    \fill[cWarn] ($(t.west)+(2.6pt,0)$) -- ++(1.8pt,-2.0pt) -- ++(4.2pt,0)
      -- ++(0,4.0pt) -- ++(-4.2pt,0) -- cycle;
    \fill[cBad] ($(t.west)+(5.6pt,0)$) circle (0.65pt);
  }
&
The model adds $\max(0,\,23-\mathit{missLat})$ per miss after L2 timing.
Halving L2 tag latency moves \texttt{MD} by $-5$ cycles with the term,
$-2{,}941$ without.
\\
\addlinespace[2pt]
Victim writeback
\newline\tikz[baseline=(t.base)]{\node[fill=cBad, rounded corners=2pt, inner xsep=2.4pt, inner ysep=0.8pt,
          text=cWarn, font=\sffamily\scriptsize] (t) {\hspace{7pt}missing mechanism};
    \fill[cWarn] ($(t.west)+(2.6pt,0)$) -- ++(1.8pt,-2.0pt) -- ++(4.2pt,0)
      -- ++(0,4.0pt) -- ++(-4.2pt,0) -- cycle;
    \fill[cBad] ($(t.west)+(5.6pt,0)$) circle (0.65pt);
  }
&
RTL writes back only dirty victims, the model on store requests.  Dirty--clean load penalty per probe: 10.9 cycles in RTL, 0 in the model.
\\
\bottomrule
\end{tabularx}
\end{table}

First, the RTL caps each integer queue separately while the model uses
gem5's global issue width, so at under $0.7\%$ cycle error on the
diagnostic workloads it can issue twice as many instructions per cycle as
the hardware permits. Second, a floor on load-miss completion covers an
interval the L2 already accounts for, masking parameter sensitivity:
halving the L2 tag latency barely moves the cycle count. Third, writeback
depends on the request type rather than the victim's state, removing the
dirty-victim load penalty seen in RTL.

These examples show what free-form edits leave unchecked: an omitted RTL
constraint, an added term with no RTL counterpart, and a modelled component, here the cache, whose behaviour
differs from RTL.
Following Fig.~\ref{fig:teaser}, \autoperf{} targets the first
type through sliced-RTL coverage checks, the second through
exclusive delay ownership, and the third through residual
calibration.

\begin{figure*}[t]
\centering
\includegraphics[width=\textwidth]{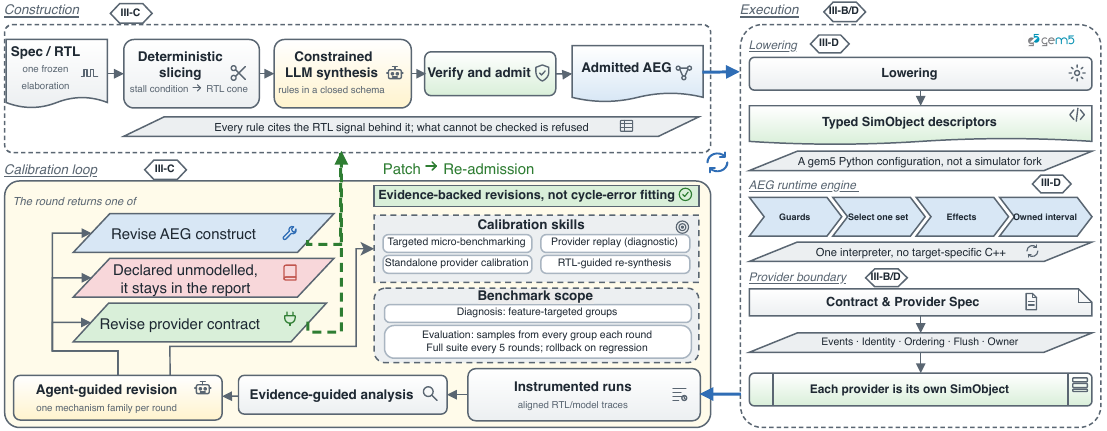}
\caption{The \autoperf{} construction and calibration loop.
RTL evidence guides \aeg{} construction; deterministic checks
admit models for execution by a shared \aeg{} runtime in gem5.
Trace feedback guides revisions or identifies unmodelled residuals.}
\label{fig:overview}
\end{figure*}

\section{\autoperf}
\label{sec:design}

\subsection{Overview}
\label{sec:overview}

\autoperf{} builds a cycle-level model from a frozen RTL elaboration as
an Arch Event Graph (\aeg), admits it through structural checks, executes
it in \autocpu{} within gem5, and revises it from paired RTL and model
traces (Fig.~\ref{fig:overview}).

\subsection{Arch Event Graph}
\label{sec:aeg}
An \aeg{} encodes instruction progress as model data through
residencies (pipeline stages or wait states), typed guarded
transitions, resources and timing constraints.
Resources specify capacities, ports and ordered state;
timing constraints specify eligibility and delays. Arbitration constructs declare how competing enabled transitions are
ordered when a capacity or width limit binds, by a declared policy and
priority order.
At runtime, each dynamic instruction is a token carrying
architectural and microarchitectural fields. Tokens occupy the
declared residencies and advance through transitions selected
under these constraints. Each construct carries an RTL source anchor.
Fig.~\ref{fig:load} illustrates this mapping for a dynamic load and its memory-provider boundary.

\paragraph{Providers}
Providers allow the \aeg{} to model interactions with components
without expanding their internal behaviour into transitions.
Provider implementations execute component algorithms and maintain
internal state. Each provider contract is part of the \aeg{},
specifying the provider's role, operation classes, boundary events,
response matching, ordering, backpressure, flush policy and
owned timing interval (Fig.~\ref{fig:load}b).
The contract separates boundary behaviour from implementation,
allowing reuse of gem5 components. Core-side constraints such as
issue width remain explicit in the \aeg{}.

In Fig.~\ref{fig:load}c, t1's guard requires ready operands,
a free LSQ entry and provider readiness. Until t1 is selected,
the token remains in \texttt{ISSUE\_READY}. The transition
allocates the entry, issues a request accepted that cycle
and moves the token to \texttt{WAIT\_DCACHE}.
Its one-cycle update overlaps the provider-owned interval.
Transition t2 requires a matching response; when selected, it
publishes the result, releases the entry and moves the token to
\texttt{COMPLETED}, adding no \aeg{} latency.
\paragraph{Single-owner timing}
Every declared delay has exactly one owner. An \aeg-owned interval
runs from transition selection until the token becomes eligible
for its next guard evaluation; a provider-owned interval runs
from request acceptance to visibility
of the matching response. Response-gated transitions add no \aeg{}
latency; post-response delays require separate \aeg-owned transitions.
Declaring latency for the same interval on both sides is rejected
at normalisation, lowering and runtime. The rule concerns accounting; several blockers can coexist.

\paragraph{Why this representation}
The \aeg{} is \textbf{executable} as a gem5 configuration with
reusable providers; \textbf{checkable} through a closed schema,
RTL anchors and single-owner timing; and \textbf{attributable}
through explicit delay ownership and named boundary events that help
localise discrepancies to core-side constructs or provider behaviour.

\subsection{Agent Flow}
\label{sec:extraction}

\begin{figure*}[t]
\centering
\includegraphics[width=\textwidth]{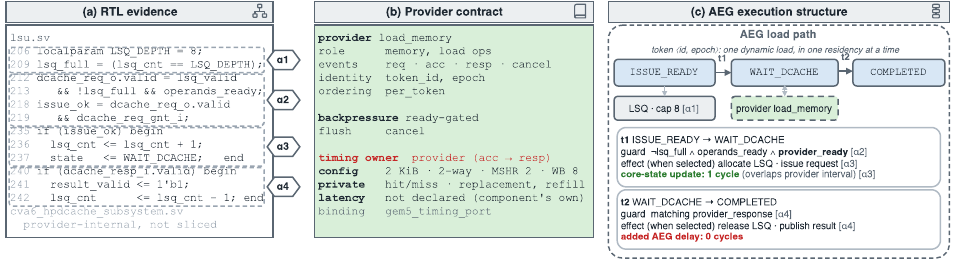}
\caption{A load mapped from RTL evidence to an \aeg{}.
Anchors $\alpha_1$--$\alpha_4$ link RTL to resource, guard
and transition declarations.
The provider owns the acceptance-to-response interval;
t1's state update overlaps it, and t2 adds no \aeg{} latency.}
\label{fig:load}
\end{figure*}

\paragraph{Construction}
\emph{Deterministic slicing} starts from the core's stall conditions.
A Verilator XML AST front end decomposes progress conditions into
Boolean terms, packaging each term and its two-to-three-level cone
of influence as an obligation packet; deeper logic is retrieved
on demand through the indices below.
Outside the caches and test harness, the slicer emits 644 packets
over 1{,}142 terms for CVA6 and 923 over 2{,}270 for RSD.
\emph{Constrained LLM synthesis} incrementally builds a candidate
\aeg{}, supplying the agent each round with open packets and related
candidate constructs. Custom signal and source-code indices retrieve
packet-relevant RTL without loading the full source. Retrieved spans
are recorded so admission can verify edit evidence links against
the RTL actually inspected.
Based on this evidence, the agent assigns a mechanism to a provider
if it maintains relatively complex internal state, interacts with
the core through an explicit request/response contract, and does
not directly expose that state to core-side selection; caches and
branch predictors are examples.
The agent returns evidence-linked, stable-ID edits to core-side
constructs, explicitly builds provider contracts, and marks each
packet as modelled, provider-internal, inactive, or \emph{unmodelled} with a recorded reason.
In Fig.~\ref{fig:load}, the stall term \texttt{lsq\_full} yields a
packet with \texttt{LSQ\_DEPTH} and \texttt{lsq\_cnt} in its cone.
The agent declares the LSQ resource with capacity 8 ($\alpha_1$), adds
$\neg$\texttt{lsq\_full} to t1's guard ($\alpha_2$), and marks the
packet modelled; the cache stays behind its contract.

\paragraph{Admission}
\emph{Verify and admit} checks schema validity, RTL evidence links
and packet dispositions, rejecting invalid patches with diagnostics.
In the RSD rounds with retained submission logs, admission rejected
$46\%$ of submitted patches.
Execution requires coverage of all required obligations and successful
lowering to runtime descriptors: \emph{unmodelled} packets do not
satisfy required obligations, and core-side flush and replay cannot
be delegated to providers. These checks establish coverage and
traceability, not semantic equivalence: an admitted guard can still differ
from RTL (Section~\ref{sec:mechanism}), and timing agreement is assessed
by later RTL comparisons. Cycles are compared only once the instruction streams match exactly.

\paragraph{Execution}
We implement an \aeg{} runtime engine in gem5 to execute the
admitted model, with each provider implemented as a separate
SimObject (Section~\ref{sec:runtime}).

\paragraph{Feedback}
A calibration loop refines the admitted model using
evidence-guided analysis tools and calibration skills.
\textbf{\emph{(1) Feature-targeted diagnosis:}}
Micro-benchmarks are grouped by the microarchitectural
mechanisms they test, such as dependency handling, resource
contention, memory ordering, and branch prediction and recovery.
Diagnosis uses the groups relevant to the suspected mechanism;
regression evaluation follows the separate schedule described below.
\textbf{\emph{(2) Trace-based diagnosis:}}
Non-intrusive monitors collect aligned RTL and model traces
of committed instructions, per-instruction stage-entry cycles,
per-cycle stall terms, provider-boundary events including
wrong-path traffic, and predictor events.
Analysis compares boundary events to identify discrepancies
involving provider interactions, then uses stage-entry cycles
to locate each token's first divergent residency.
Divergences are grouped by residency and operation class.
At the implicated residency, a confusion matrix compares
RTL stall terms with model blockers to identify candidate
missing or incorrect constraints, linked to construct IDs
and RTL anchors.
This diagnosis currently covers guard-level blockers, not
full arbitration or port-selection decisions.
Mismatches in measurement semantics are corrected in the probe manifest rather than in the model.

\paragraph{Revision}
We provide four calibration skills with guidance on their
applicability and diagnostic procedures. The agent selects
which skills to apply based on current trace discrepancies and
candidate causes. Each round addresses one mechanism family,
analysing timing overestimation and underestimation separately.
\textbf{\emph{(1) Targeted micro-benchmarking:}}
The agent selects or constructs micro-benchmarks to isolate a
candidate constraint and test whether it explains the discrepancy.
\textbf{\emph{(2) Provider replay:}}
By replacing live provider behaviour with recorded boundary events,
the agent tests candidate causes in the core-side model or other providers under
fixed boundary behaviour. Replay does not replace the provider
implementation in the resulting model.
\textbf{\emph{(3) Standalone provider calibration:}}
The agent exercises the actual provider with RTL-recorded requests
and the required interaction context, comparing outputs and response
timing against RTL to guide configuration or implementation changes.
\textbf{\emph{(4) RTL-guided re-synthesis:}}
The agent revisits the implicated RTL cone of influence to check and revise
the corresponding \aeg{} construct.
The resulting evidence guides revisions to core-side constructs
or provider configurations, implementations or contracts,
or an explicit \emph{unmodelled} disposition.
Discrepancies smaller than one cycle over the measured region
are not pursued.
Every patch passes the same admission checks before re-execution
to reassess the implicated trace discrepancy and cycle error.
After each round, regression evaluation samples micro-benchmarks
from every feature group; revisions that introduce regressions
are rolled back.
The full suite runs every five revision rounds in our experiments
to check for regressions missed by sampling.
\subsection{\autocpu: The Runtime}
\label{sec:runtime}

\autocpu{} is a gem5 CPU SimObject that hosts the
\aeg{} runtime engine, reusing gem5's functional execution
and port infrastructure.
Lowering maps \aeg{} constructs to typed SimObject
descriptors in a gem5 Python configuration.  The runtime engine is target-agnostic: it interprets the descriptors of any \aeg{} that conforms to the model semantics.

Each cycle, the engine first incorporates provider events,
then checks which token transitions are enabled by their
guards. These checks leave state unchanged, so all candidates
see the same snapshot. An enabled transition is not necessarily
selected: candidates may compete for resources or together
exceed an issue or commit width.
The engine therefore chooses a set that can execute together
within all capacity and width limits, then applies its effects
as one atomic update. When several such sets exist, the \aeg{}'s
arbitration constructs decide between them. Selecting before updating prevents
earlier transitions from changing the eligibility of later
ones within the same cycle.
For each moved token, the engine schedules its timing interval
with exactly one owner, as specified by the \aeg{}.
Per-cycle checks enforce capacity and width limits, interval ownership and atomic updates; a violation stops execution.

We maintain a library of existing gem5 SimObject
components, matching each provider construct to a component
for reuse or adaptation and implementing a new one only when
no suitable match exists.
Each provider exchanges contract-defined boundary events with
the engine, while core-side scheduling remains under \aeg{}
control. A provider is checked at two points. At admission, its contract must be complete and must lower to a valid runtime descriptor;
during execution, the engine enforces the ordering, backpressure
and flush policy that the contract specifies.
Beyond these checks, the interface also supports
provider replay and standalone calibration against an RTL reference.
For providers whose boundary is instrumented with RTL counters,
the provider's event counts are further compared against those
counters over the same region of interest (ROI).
\section{Evaluation}
\label{sec:evaluation}

\begin{figure*}[t]
\centering
\includegraphics{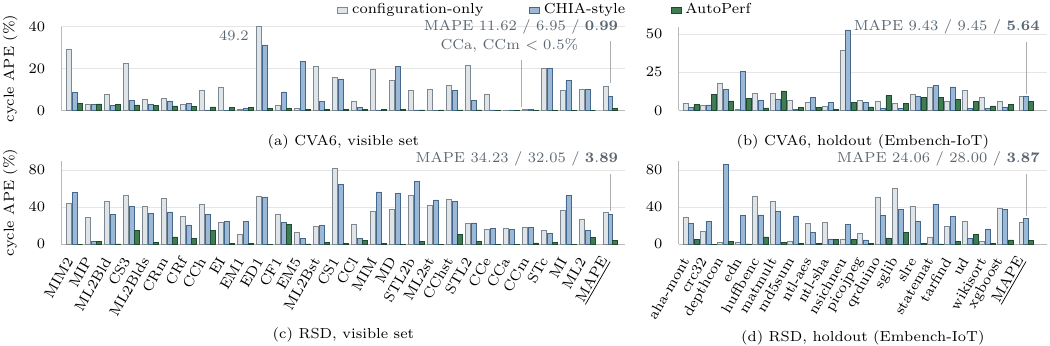}
\caption{Per-program cycle APE on CVA6 (top) and RSD (bottom); \autoperf{} has the lowest MAPE in all four panels. Kernel names follow the microbench families: C control, E execution, M memory, ST store.}
\label{fig:accuracy}
\end{figure*}

\subsection{Setup}
\label{sec:setup}

\paragraph{Targets, workloads and metrics}
We evaluate in-order CVA6~\cite{zaruba_cost_2019} (\texttt{cv32a6\_imac\_sv32}) and out-of-order
RSD~\cite{mashimo_open_2019}, both RV32 integer cores running bare-metal kernels, against RTL. The
calibration suite (the visible set in Figs.~\ref{fig:accuracy}
and~\ref{fig:cpi}) comprises 28 kernels of the microbench
suite~\cite{nowatzki_microbench_2015} also used by CHIA, grouped by mechanism family;
the 19-program Embench-IoT holdout was fixed before construction and
withheld from all construction and calibration. A program is
scored only when its committed-instruction stream matches RTL; the three
methods of Fig.~\ref{fig:accuracy} are scored on all 47 programs of both cores. We report cycle MAPE (mean
per-program absolute percentage error against RTL).
BOOM is out of scope: our front end slices hand-written SystemVerilog,
whereas BOOM's RTL is generated from Chisel, and we report no numbers for
a model that has not passed admission.

\paragraph{Agent and hosts}
\autoperf{} runs Claude Code with GLM-5.2.  The human-authored infrastructure
is the \aeg{} schema, the probe manifest and the runtime, including the gem5
component library from which providers are drawn
(Section~\ref{sec:runtime}).  The \aeg{} constructs, the provider contracts and
every calibration patch are agent-authored and were not edited by hand.  All
runs used one x86 server (Core i9-12900, 64\,GB).

\paragraph{Baselines}
\textbf{Configuration-only} aligns gem5 MinorCPU and O3CPU parameters
(widths, capacities, predictor and cache geometry, functional-unit
latencies) with CVA6 and RSD at the Python configuration layer, without
modifying C++ source. \textbf{CHIA-style} ports CHIA's controller and
tools, including counter mapping and trace dumps, from BOOM to our two
designs under test (DUTs); it runs Claude Code with GLM-5.2, may edit both
configuration and C++ source, and selects candidates by aggregate cycle
error. Both start from the same untuned gem5 seed (calibration MAPE
$188.29\%$ on CVA6, $38.25\%$ on RSD). \autoperf{} and CHIA-style are each
limited to 30 rounds on CVA6 and 60 on RSD, stopping early below $1\%$ calibration MAPE (Table~\ref{tab:inventory}); CHIA's original BOOM campaign ran 202
iterations over about 10.5 days~\cite{cui_chia_2026}.
\begin{table}[!b]
\caption{Construction Cost and Admitted AEG Size}
\label{tab:inventory}
\centering\footnotesize
\setlength{\tabcolsep}{2.0pt}
\renewcommand{\arraystretch}{0.92}
\begin{tabularx}{\linewidth}{@{\hspace{4pt}}l *{4}{>{\centering\arraybackslash}X}@{\hspace{4pt}}}
\toprule
& \multicolumn{2}{c}{\textbf{CVA6}} & \multicolumn{2}{c}{\textbf{RSD}} \\
\cmidrule(lr){2-3}\cmidrule(lr){4-5}
& \textsc{AutoPerf} & CHIA-style & \textsc{AutoPerf} & CHIA-style \\
\midrule
Rounds          & 26 & 30 & 60 & 60 \\
Hours (h)       & 26.4 & 18.6 & 57.0 & 43.8 \\
\end{tabularx}
\begin{tabularx}{\linewidth}{@{\hspace{4pt}}l *{5}{>{\centering\arraybackslash}X}@{\hspace{4pt}}}
\toprule
\textbf{AEG size} & \textbf{Res.} & \textbf{Trans.} & \textbf{Rsrc.} & \textbf{Arb.} & \textbf{Prov.} \\
\midrule
CVA6 & 17 & 54 & 15 & 18 &  7 \\
RSD  & 38 & 59 & 28 & 24 & 13 \\
\bottomrule
\end{tabularx}\par
\vspace{2.5pt}
\noindent\parbox{\linewidth}{\scriptsize\raggedright Res.: residencies;
Trans.: transitions; Rsrc.: resources;\\ Arb.: arbitration constructs;
Prov.: providers.}\par
\end{table}

\subsection{Cycle Accuracy}
\label{sec:ladder}

Fig.~\ref{fig:accuracy} shows per-program cycle APE for all three
methods on both suites. Holdout MAPE is $5.64\%$ on CVA6 and $3.87\%$ on
RSD, $1.7\times$ and $7.2\times$ below CHIA-style; on the calibration
kernels the gap is $7.0\times$ and $8.2\times$. The CHIA-style port does
reduce error from the seed, to $6.95\%$ on CVA6, and
Table~\ref{tab:mechanism} shows where its RSD error remains: in
branch-recovery events. On CVA6 its gain over configuration-only on the
calibration kernels does not carry over to the holdout, whereas
\autoperf{} improves both; Section~\ref{sec:mechanism} localises the
largest holdout error of \autoperf{} to a single forwarding path.
\begin{figure}[!b]
\centering
\includegraphics[width=\linewidth]{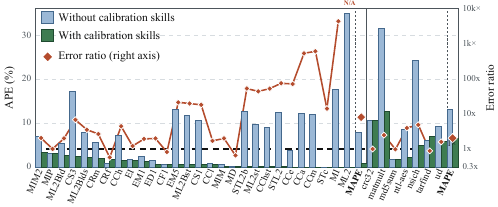}
\caption{CVA6 calibration-skills ablation.
ML2's ratio is undefined because its with-skills APE is zero.}
\label{fig:ablation}
\end{figure}

\paragraph{Calibration-skills ablation}
Fig.~\ref{fig:ablation} shows that removing the four calibration skills
and their usage guidance on CVA6, while keeping the loop, initial model,
LLM, workloads, and budget unchanged, raises cycle MAPE from $0.99\%$
to $7.99\%$ on the calibration kernels and from $6.49\%$ to $13.23\%$
on the seven Embench-IoT programs evaluable in both settings; the model
built without the skills does not run the remaining twelve holdout programs to completion.

\subsection{Mechanism Agreement and Residual Diagnosis}
\label{sec:mechanism}
\autoperf{} reaches its lower cycle errors without free-form simulator
edits: core-side constraints are \aeg{} constructs, provider delays are
declared in contracts, and every patch passed admission with no hand edits.

\paragraph{Counter-level agreement}
\begin{table}[!t]
\caption{Mapped-event APE (\%) against RTL over the same ROI.
Event rows include calibration kernels with at least 10 RTL events;
cycle MAPE uses all 28. cfg: configuration-only baseline.}
\label{tab:mechanism}
\vspace{-3pt}
\centering\footnotesize
\renewcommand{\arraystretch}{0.93}
\setlength{\tabcolsep}{3pt}
\begin{tabularx}{\linewidth}{@{\hspace{4pt}}c>{\raggedright\arraybackslash}Xrrr@{\hspace{4pt}}}
\toprule
 & \textbf{Metric} & cfg & CHIA-style & \textsc{AutoPerf}{} \\
\midrule
\multirow{7}{*}{\rotatebox[origin=c]{90}{\textbf{CVA6}}}
 & Branch misprediction events & 13.89 & 12.27 & \textbf{1.14} \\
 & I-cache line fills & 11.22 & 6.48 & \textbf{5.42} \\
 & I-cache accesses$^{\dagger}$ & 60.53 & 59.09 & 31.05 \\
 & D-cache accesses & 10.33 & 10.44 & \textbf{4.10} \\
 & D-cache read-miss events & 46.21 & 24.59 & \textbf{0.68} \\
 & D-cache read-miss rate & 74.23 & 52.69 & \textbf{9.74} \\
 & cycles (reference) & 11.62 & 6.95 & \textbf{0.99} \\
\midrule
\multirow{4}{*}{\rotatebox[origin=c]{90}{\textbf{RSD}}}
 & Branch recovery events & 77.64 & 66.95 & \textbf{5.93} \\
 &I-cache miss events & 18.29 & 7.57 & \textbf{5.35} \\
 & D-cache load-miss allocations & 7.87 & 12.61 & \textbf{2.46} \\
 & cycles (reference) & 34.23 & 32.05 & \textbf{3.89} \\
\bottomrule
\end{tabularx}\par
\vspace{1.5pt}
\noindent\parbox{\linewidth}{\scriptsize\raggedright $^{\dagger}$Not
comparable: RTL samples a per-cycle request level; the models count requests.}\par
\vspace{-4pt}
\end{table}

Table~\ref{tab:mechanism} reports errors in branch and cache counters
from RTL monitors, mapped to counterparts in both baselines and
\autoperf{} over the same ROI. Committed-instruction class counts agree
exactly, and \autoperf{} has the lowest error on every directly comparable
counter and miss-rate metric on both cores. On \texttt{CRf}, CHIA-style
reaches $3.28\%$ cycle error while undercounting branch mispredictions by
$23.21\%$; \autoperf{} reaches $1.77\%$ with 10,965 mispredictions against
10,955 in RTL.
\paragraph{Residual-error diagnosis}
\begin{table}[t]
\caption{Same-ROI issue-stall counts in RTL and the model. RAW: issue
blocked by an operand dependency; starved: no valid instruction at issue;
FU busy: functional unit not ready.}
\label{tab:c3}
\centering\scriptsize
\setlength{\tabcolsep}{2.5pt}
\renewcommand{\arraystretch}{1.00}
\begin{tabular*}{\linewidth}{@{\hspace{4pt}\extracolsep{\fill}}lrrrrrr@{\hspace{4pt}}}
\toprule
\multirow{2}{*}{\textbf{Program}}
  & \multicolumn{2}{c}{\textbf{RAW}}
  & \multicolumn{2}{c}{\textbf{starved}}
  & \multicolumn{2}{c}{\textbf{FU busy}} \\
\cmidrule(lr){2-3}\cmidrule(lr){4-5}\cmidrule(lr){6-7}
  & RTL & Model & RTL & Model & RTL & Model \\
\midrule
MD  & 24,628 & 24,812 & 59 & 52 & 0 & 0 \\
STc & 21 & 44 & 16,516 & 16,481 & 0 & 1 \\
EM1 & 1 & 0 & 50 & 33 & 255 & 257 \\
\midrule
CRf & 162 & 13,546 & 63,205 & 33,002 & 8 & 9,376 \\
MIP & 27,474 & 49,482 & 19,500 & 26 & 32,986 & 4 \\
ED1 & 0 & 759 & 39 & 36 & 769 & 1 \\
\bottomrule
\end{tabular*}
\end{table}

The diagnostics also report the mismatches that remain when calibration
stops (round 26 on CVA6, calibration MAPE below $1\%$).
Table~\ref{tab:c3} compares RTL issue-stage stalls with \aeg{} queue-head
guard counts over the same ROI; each mismatch is linked to a construct ID
and an RTL anchor, so calibration can resume from it. The dominant terms
agree on \texttt{MD}, \texttt{STc} and \texttt{EM1}; on \texttt{CRf},
\texttt{MIP} and \texttt{ED1} the model attributes more waiting to operand
dependencies. On \texttt{MIP} and \texttt{ED1} the model waits for
the divider as a provider response rather than a busy functional unit;
on \texttt{MIP} the wait totals 32,986 cycles, equal to the RTL FU-busy count, but falls
in none of the three guard columns of Table~\ref{tab:c3}. On
\texttt{CRf}, at $1.77\%$ cycle error and a
matching misprediction count, the model advances the correct-path
instruction to issue earlier than RTL after a flush and then waits on
operands where RTL is still starved: a recovery-timing discrepancy left
in the delivered model. The same tools localise CVA6's largest holdout
error, $12.8\%$ on \texttt{matmult-int}, to multiply-result forwarding:
RTL and the model expose dependent instructions to the result at
different times, implicating the \aeg{} dependency guards.

\paragraph{Workload bottleneck analysis}
\begin{figure}[!t]
\centering
\includegraphics{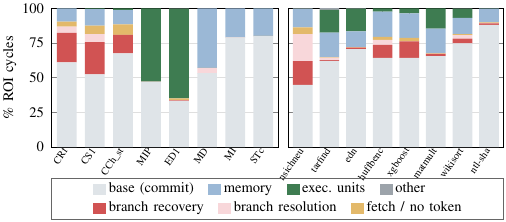}
\caption{CVA6 ROI cycle breakdown from \aeg{} runtime decision
traces on calibration (visible set) and holdout workloads. Base denotes
retirement cycles; other categories identify sources of stalled progress.}
\label{fig:cpi}
\end{figure}

Fig.~\ref{fig:cpi} partitions ROI cycles from the \aeg{} runtime's
decision traces: cycles with retirement form the \emph{base}, and every
other cycle is charged to the blocking guard, arbitration outcome or
provider wait, with branch recovery and fetch/no-token cycles reported
separately. A blocked cycle inside a flush gap goes to its blocker and
only the gap's refill cycles to branch recovery, so each cycle has one
owner. As in a CPI stack~\cite{eyerman_mechanistic_2009}, this is an
accounting convention within the model; it does not establish that
removing the charged blocker would recover those cycles in RTL. The profiles
match workload character: on the division-heavy \texttt{MIP} (5,500
divisions), the single non-pipelined divider dominates the stalls and
overlapping I-cache waits receive little attribution.

\subsection{Construction Cost and Simulation Throughput}
\label{sec:cost}

\begin{figure}[!htb]
\centering
\includegraphics{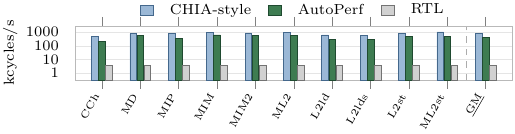}
\caption{Simulation throughput of \autoperf{}, CHIA-style,
and RTL in simulated kcycles per host second; GM is the geometric mean.}
\label{fig:speed}
\end{figure}

Table~\ref{tab:inventory} reports campaign costs and admitted
\aeg{} sizes. \autoperf{} takes 1.4$\times$ and 1.3$\times$ the wall-clock time of CHIA-style on CVA6 and RSD for no more rounds, owing to the slower general-purpose \aeg{} engine, decision-trace collection, and more frequent rebuilds.
Fig.~\ref{fig:speed} compares throughput on the same out-of-order
core and ROI using three-run medians. \autoperf{} achieves
205--649\,kcycles/s (GM: 425), versus 803 for CHIA-style
gem5 and 3.8 for Verilator RTL simulation: 53\% of gem5 throughput
and 112$\times$ RTL throughput. The gem5 gap reflects a
cross-CPU executor against a DUT-specific model.

\subsection{Limitations}
\label{sec:limitations}
The front end operates on fine-grained SystemVerilog slices, which limits
the scope and scale of supported designs; higher-level hardware DSLs and
coarser slices are future work. Evaluation uses a single LLM, so
robustness across models is unverified. The CHIA-style baseline is our
own port, run under round budgets well below CHIA's original campaign,
and each method ran once per target, so run-to-run variance is not
characterised. Attribution is validated against traces and counters, not
against RTL design interventions. The general-purpose \aeg{} executor remains slower than a
DUT-specific gem5 model; DUT-specific scheduling and less runtime
bookkeeping could narrow the gap while preserving attribution.
\section{Conclusion}
\label{sec:conclusion}
End-to-end calibration can reduce cycle error without revealing
which timing mechanisms are missing or which components account
for delays. \autoperf{} makes these mechanisms explicit through
an \aeg{} with component contracts and a single owner for each
wait interval, subject to deterministic structural and evidence-link checks before execution in gem5. The resulting models outperform
both baselines in cycle accuracy while supporting construct-level delay attribution, showing a path to
automatically constructed simulators that are both accurate and attributable.

\balance
\bibliographystyle{IEEEtran}
\bibliography{references}

\end{document}